\documentclass[11pt,letterpaper]{article}
\usepackage[T1]{fontenc}
\usepackage[utf8]{inputenc}
\usepackage{mathptmx}
\usepackage{courier}
\usepackage[margin=1in]{geometry}
\usepackage{microtype}
\usepackage{graphicx}
\usepackage{array,longtable,booktabs}
\usepackage{ragged2e}
\usepackage{caption}
\usepackage{placeins}
\usepackage{fvextra}
\usepackage{xurl}
\usepackage{hyperref}
\hypersetup{colorlinks=true,linkcolor=black,urlcolor=blue,
  pdftitle={Replay Resilience in Vehicle Networks},pdfauthor={Ashwin Kulkarni},
  pdfsubject={Research perspective and proposed RRT evaluation framework}}
\newlength{\RRTTableWidth}
\begin{document}
\justifying
\setlength{\parindent}{0pt}
{\LARGE\bfseries Replay Attack Resilience in Automotive CAN and CAN FD Networks : An Evaluation Framework for ECU Resets and Software Updates\par}
\vspace{5pt}
Research perspective and proposed evaluation framework\par
\vspace{5pt}
{\small \textbf{Ashwin Kulkarni\\
}Independent Researcher, Automotive Cybersecurity and Embedded Systems\\
Correspondence: \href{mailto:ashwinraibag@gmail.com}{ashwinraibag@gmail.com}\\
EDAS ID: 2496768\\
Google Scholar: \url{https://scholar.google.com/citations?user=PpOgFzEAAAAJ&hl=en}\par}
\begin{abstract}
Replay protection depends on trustworthy receiver context that can be disturbed by resets, software updates, gateway changes, and key rotation. This article proposes Replay Resilience across Transitions (RRT), an evaluation framework for Classical CAN and CAN FD systems. Its central proposal is to compose lifecycle transitions with message-level decision rules and bind every observation to the software, configuration, and security context before and after the event. RRT separates authentication, non-repetition, sample timeliness, configuration compatibility, and application delivery; defines twelve scenario families; and specifies property-level outcomes, legitimate-traffic obligations, and a minimum evidence record. It builds on existing CAN authentication and configuration-aware testing research rather than introducing a new cryptographic mechanism. A machine-validatable record schema and an offline receiver-restart example accompany the proposal. The example uses explicitly constructed traces to demonstrate the decision logic; no new network experiments, comparative performance results, or production-vehicle validation are reported. The framework's practical benefit remains to be established through implementation and independent evaluation.
\end{abstract}
{\small Keywords: automotive cybersecurity; CAN; CAN FD; Cybersecurity, AUTOSAR SecOC; freshness; replay protection; replay resilience; lifecycle transitions; evaluation framework; software updates; ECU recovery; autonomous vehicles.\par}
\section{The problem is a change in trusted context}\label{sec:1}

A message that was correctly authenticated yesterday should not become acceptable today merely because a receiver restarted. Likewise, a successful software installation should not silently change which sender, key, counter, or data layout a receiver trusts. These examples motivate the question examined here: what evidence establishes replay resilience while a vehicle network changes state?

Foundational vehicle-security experiments demonstrated that compromised components and external interfaces could affect internal communication and vehicle functions. Those studies establish the relevance of trust boundaries; they do not describe the security architecture of every present-day vehicle.\footnote{Koscher et al. "\href{https://checkoway.net/papers/car2010/car2010.pdf}{Experimental Security Analysis of a Modern Automobile}." 2010 IEEE Symposium on Security and Privacy (2010). DOI: 10.1109/\allowbreak{}SP.2010.34. Abstract and introduction; historical case study only.} \footnote{Checkoway et al. "\href{https://www.usenix.org/conference/usenix-security-11/comprehensive-experimental-analyses-automotive-attack-surfaces}{Comprehensive Experimental Analyses of Automotive Attack Surfaces}." 20th USENIX Security Symposium (2011). Abstract; historical case study only.}

The operational motivation is equally direct. NHTSA's 2022 voluntary cybersecurity guidance calls for incident response and recovery, alongside risk-based protection. Its scope includes vehicle equipment and software throughout their lifecycle. A communication defense should therefore be assessed both while it operates normally and while its necessary state is being restored.\footnote{NHTSA. "\href{https://www.nhtsa.gov/sites/nhtsa.gov/files/2022-09/cybersecurity-best-practices-safety-modern-vehicles-2022-tag.pdf}{Cybersecurity Best Practices for the Safety of Modern Vehicles}." Updated September 2022; voluntary guidance (2022). Printed scope and guidance on response and recovery; non-binding.}

This article proposes the Replay Resilience across Transitions (RRT) framework for organizing that assessment. The proposed extension is a sequence of lifecycle events and message challenges, with explicit release conditions and before/\allowbreak{}after configuration provenance. Existing message-level authentication and freshness oracles remain part of the method. Autonomous trucking provides an integration context; the examples contain no proprietary fleet data or company architecture.

The article makes four contributions.

\textbf{C1. Explicit observations and decision contract (Sections 3 and 10).} Authentication, non-repetition, timeliness, compatibility, and delivery are recorded separately, with receiver return codes distinguished from enforcement verdicts.

\textbf{C2. Lifecycle sequence obligations (Sections 5 and 9).} Twelve scenario families connect a declared transition to subsequent challenges, release conditions, and legitimate-traffic obligations.

\textbf{C3. Property-level outcomes and measures (Section 10).} Security, availability, recovery, and procedure validity remain distinguishable; a receiver that rejects every message cannot pass a recovery case.

\textbf{C4. Evidence contract and worked example (Section 11 and Appendices B and I).} A versioned JSON Schema, constructed T02 records, and a scoped offline evaluator make the proposed reporting and decision rules inspectable.

\section{Scope and relationship to existing work}\label{sec:2}

This article is a targeted research perspective rather than a systematic review. The source set covers CAN authentication, SecOC freshness, reset and synchronization behavior, software update security, CAN evaluation datasets, and a design example of dynamic CAN-database selection. The original source passages were checked on 4 December 2026; the routing preprint sections and patent abstract were checked on 5 December 2026. The citations and Appendix F identify the extent of checking. Public standards summaries support scope statements; no clause-level conformity claim is inferred from standards whose full text was unavailable.

Lotto and colleagues compare CAN authentication protocols using both security and operational criteria, including resynchronization and compatibility. Their work already establishes that deployment requirements belong in a protocol comparison. The present proposal instead takes a particular network transition as the unit of evaluation and asks which evidence is needed before and after it.\footnote{Lotto et al. "\href{https://pure.tudelft.nl/ws/portalfiles/portal/251483719/A_Survey_and_Comparative_Analysis_of_Security_Properties_of_CAN_Authentication_Protocols.pdf}{A Survey and Comparative Analysis of Security Properties of CAN Authentication Protocols}." IEEE Communications Surveys \& Tutorials 27, no. 4: 2470-2504 (2025). DOI: 10.1109/\allowbreak{}COMST.2024.3486367. Sections VII-IX; first published online in 2024.}

CAST-SecOC is the closest methodological predecessor: it combines configuration-aware test construction with mechanism observations, application delivery, timing, and traceable evidence. RRT therefore proposes a sequence-based extension covering reset, update, and recovery boundaries, rather than claiming those individual observations as new. CAST-SecOC Section 5.6.2 identifies a persistence-related mutant whose behavior required a reset or restart to become observable. That finding motivates a concrete future comparison: whether added lifecycle sequences expose faults that the selected baseline vectors leave unobserved. This article does not execute that comparison.\footnote{Xu, Wang, and Ma. "\href{https://www.mdpi.com/1424-8220/26/19/6004}{CAST-SecOC: A Configuration-Aware Multidimensional Testing Method for AUTOSAR SecOC over CAN FD}." Sensors 26, no. 19: 6004 (2026). DOI: 10.3390/\allowbreak{}s26196004. Selected full-text Sections 3.2-3.3, 4.5, and 5.6.2-5.7; mechanism oracles and persistence-related test adequacy.}

Other sources address complementary parts of the problem. vatiCAN studies authentication with compatibility for legacy components. BusCount develops a freshness mechanism with a formal model and hardware realization. CANASTA analyzes authentication's effect on real-time schedulability. Together, these works show why one mechanism cannot be compared with another solely through a headline detection rate or cryptographic execution time.\footnote{N\"{u}rnberger and Rossow. "\href{https://cispa.de/en/research/publications/68119---vatican---vetted-authenticated-can-bus}{vatiCAN: Vetted, Authenticated CAN Bus}." Cryptographic Hardware and Embedded Systems - CHES 2016, LNCS 9813 (2016). DOI: 10.1007/\allowbreak{}978-3-662-53140-2\_\allowbreak{}6. Abstract; no independent reproduction.} \footnote{Zelle and G\"{u}rgens. "\href{https://onlinelibrary.wiley.com/doi/10.1155/2021/9951777}{BusCount: A Provable Replay Protection Solution for Automotive CAN Networks}." Security and Communication Networks 2021: 9951777 (2021). DOI: 10.1155/\allowbreak{}2021/\allowbreak{}9951777. Abstract and introduction; formal proof not independently checked.} \footnote{Ikumapayi et al. "\href{https://orbilu.uni.lu/handle/10993/54709}{CANASTA: Controller Area Network Authentication Schedulability Timing Analysis}." IEEE Transactions on Vehicular Technology (2023). DOI: 10.1109/\allowbreak{}TVT.2023.3258746. Abstract; no quantitative results reproduced.}

\section{Five properties that an evaluation should separate}\label{sec:3}

The framework separates five evaluation observations. Their enforcement verdicts are defined against the declared policy, rather than inferred from one another.

\textbf{Definition 1, Authenticity.} Whether verification succeeds under the declared authorized cryptographic context. Where keys are shared, the context may identify an authorized group rather than a unique physical sender.

\textbf{Definition 2, Non-repetition.} Whether delivery complies with the declared rule against reuse of an already delivered instance or a retired security context. The instance identity and acceptance scope must be explicit.

\textbf{Definition 3, Timeliness.} Whether the original application's sample age at consumption meets its declared validity limit, including uncertainty in the elapsed-time estimate.

\textbf{Definition 4, Configuration compatibility.} Whether the communicating software/\allowbreak{}configuration pair is explicitly permitted and preserves the required data interpretation and protection policy, even if authentication succeeds.

\textbf{Definition 5, Application delivery.} Whether the instance reached the consuming application, at what time, and under which delivery mode: verified, authorized override/\allowbreak{}restricted handling, or unauthorized delivery.

These are separate observations, even when an implementation combines several checks.

A transmission event and a message instance have different identifiers. Repeated transmission attempts can share one instance identity, while successive measurements can contain identical payload bytes. The evaluation identity should resolve the authorized sender or group, PDU/\allowbreak{}DataID, key/\allowbreak{}security context, epoch, and full freshness value where those concepts exist; an equivalent mechanism-specific identity must otherwise be declared. A separate sample identifier tracks the original measurement across gateways. These are evidence-record identifiers, not additional mandatory CAN-frame fields.

AUTOSAR's SecOC protocol specifies authentication of configured message data together with contextual information that includes a data identifier and, where configured, freshness. It allows different freshness and authenticator arrangements. Consequently, the label "SecOC enabled" does not identify one universal replay-protection policy; the actual profile and configuration have to be recorded.\footnote{AUTOSAR. "\href{https://www.autosar.org/fileadmin/standards/R25-11/FO/AUTOSAR_FO_PRS_SecOCProtocol.pdf}{Specification of Secure Onboard Communication Protocol}." Foundation R25-11, Document ID 969 (2025). Sections 5.1-5.3, especially PRS\_\allowbreak{}SecOc\_\allowbreak{}00103, 00208, and 00610-00630.}

The distinction between non-repetition and timeliness matters even without a reset. In a hypothetical counter-only design, an attacker suppresses a valid message that the receiver has never accepted and releases it later. A strictly advancing counter may still permit acceptance if the system has no independent way to establish maximum age. This example illustrates a property boundary, not a vulnerability claim about every counter-based implementation. BusCount explicitly examines freshness properties and synchronization under its stated model and assumptions.\footnote{Zelle and G\"{u}rgens, "\href{https://onlinelibrary.wiley.com/doi/10.1155/2021/9951777}{BusCount: A Provable Replay Protection Solution for Automotive CAN Networks}," Freshness properties and synchronization model.}

Authenticity also does not establish physical truth. A compromised authorized producer may authenticate incorrect sensor data with a current counter. Conversely, an uncompromised producer may supply an old value from an application buffer while authenticating a new transport instance. The framework therefore records the age of the underlying sample where it can be observed. It does not assign that problem to a message authentication code alone.

\section{Threat model and experimental boundaries}\label{sec:4}

The base adversary can observe, record, and inject complete frames at a declared network attachment point. Holding an original legitimate message before its first reception requires a separately justified suppression, inline, gateway, or controlled-sender capability. Delaying reinjection of a recorded copy does not establish that capability. Passive access to one segment does not imply access to all segments. The base adversary has no protected keys and cannot directly edit receiver memory.

An extended adversary may control one authorized ECU or its key material. Experiments in that category must identify the affected sender, permissions, and reachable segments. Results against an outsider must not be reported as protection against a compromised authorized source. Similarly, an authenticated synchronization message is only as trustworthy as its origin, freshness, authorization, and processing policy.

Resetting an ECU, replacing a device, corrupting a saved state image, and installing an incompatible configuration are distinct experimental interventions. They may be ordinary maintenance events, fault injections, or attacker actions if a credible access path has been established. A laboratory's ability to cause them is not evidence that a remote attacker can. CAST-SecOC's distinction between network-reachable vectors and laboratory preparation provides a useful precedent for preserving this boundary.\footnote{Xu, Wang, and Ma, "\href{https://www.mdpi.com/1424-8220/26/19/6004}{CAST-SecOC: A Configuration-Aware Multidimensional Testing Method for AUTOSAR SecOC over CAN FD}," Threat model and network/\allowbreak{}laboratory-vector distinction.}

Every run should therefore label the triggering event separately from the adversary's subsequent behavior. A reset followed by replay is meaningful under a maintenance-event model even when the attacker cannot cause the reset. The claim is that protection was evaluated during a relevant transition, with the actual access assumptions stated.

\section{A taxonomy of lifecycle transitions}\label{sec:5}

Table 1 groups transitions by the trustworthy context they may invalidate. It is an author-proposed taxonomy, not an AUTOSAR state machine or a list of mandated standard tests. A transition is relevant only when the target implementation actually has the corresponding dependency.

\begingroup
\small
\setlength{\tabcolsep}{4pt}
\renewcommand{\arraystretch}{1.13}
\setlength{\RRTTableWidth}{\dimexpr\linewidth-4\tabcolsep\relax}
\begin{longtable}{@{}>{\RaggedRight\arraybackslash}p{0.2307692\RRTTableWidth}>{\RaggedRight\arraybackslash}p{0.3230769\RRTTableWidth}>{\RaggedRight\arraybackslash}p{0.4461538\RRTTableWidth}@{}}
\caption{Proposed transition taxonomy}\label{tab:1}\\
\toprule
\hyphenpenalty=10000\exhyphenpenalty=10000 \textbf{Transition family} & \hyphenpenalty=10000\exhyphenpenalty=10000 \textbf{Context to examine} & \hyphenpenalty=10000\exhyphenpenalty=10000 \textbf{Evidence needed before protected operation resumes} \\
\midrule
\endfirsthead
\caption[]{Proposed transition taxonomy (continued)}\\
\toprule
\hyphenpenalty=10000\exhyphenpenalty=10000 \textbf{Transition family} & \hyphenpenalty=10000\exhyphenpenalty=10000 \textbf{Context to examine} & \hyphenpenalty=10000\exhyphenpenalty=10000 \textbf{Evidence needed before protected operation resumes} \\
\midrule
\endhead
\midrule
\multicolumn{3}{r}{\footnotesize Continued on the next page}\\
\endfoot
\bottomrule
\endlastfoot
Receiver restart & Replay history, reconstructed counter, epoch & Authorized recovery basis; disposition of pre-restart traffic \\
\addlinespace[3pt]
Sender restart & Counter continuity, session identity & Evidence preventing reuse of an old security context \\
\addlinespace[3pt]
Multiple-component restart & Surviving trust anchor and time source & Explicit bootstrapping assumptions; behavior when all relevant state is lost \\
\addlinespace[3pt]
Gateway or route change & Source identity, segment boundary, queued data & Preserved origin and age semantics across translation or forwarding \\
\addlinespace[3pt]
Software/\allowbreak{}configuration update & Data layout, authenticated region, key mapping & Accepted compatibility relationship between sender and receiver \\
\addlinespace[3pt]
Key change or ECU replacement & Credential identity, retirement, authorization & Controlled admission and rejection of retired contexts \\
\addlinespace[3pt]
\end{longtable}
\endgroup

A useful design review records which state survives each transition, which component may restore it, and how restoration is authenticated. Where a design relies on a surviving trusted participant, the evaluation should also include the case where that assumption is unavailable. Such a case may lie outside the claimed security model, but it should remain visible rather than being counted as a successful recovery.

\section{A proposed recovery model}\label{sec:6}

The proposed model has five conceptual states: uninitialized, recovering, protected, restricted, and faulted. A receiver starts without assuming that cached traffic is current. It enters protected operation after establishing the required context and meeting the implementation's declared release conditions. If the context becomes uncertain, it returns to recovery or restricted operation. An integrity or authorization failure may require a faulted state and an explicit service action.

\begin{figure}[!htbp]
\centering
\includegraphics[width=\linewidth]{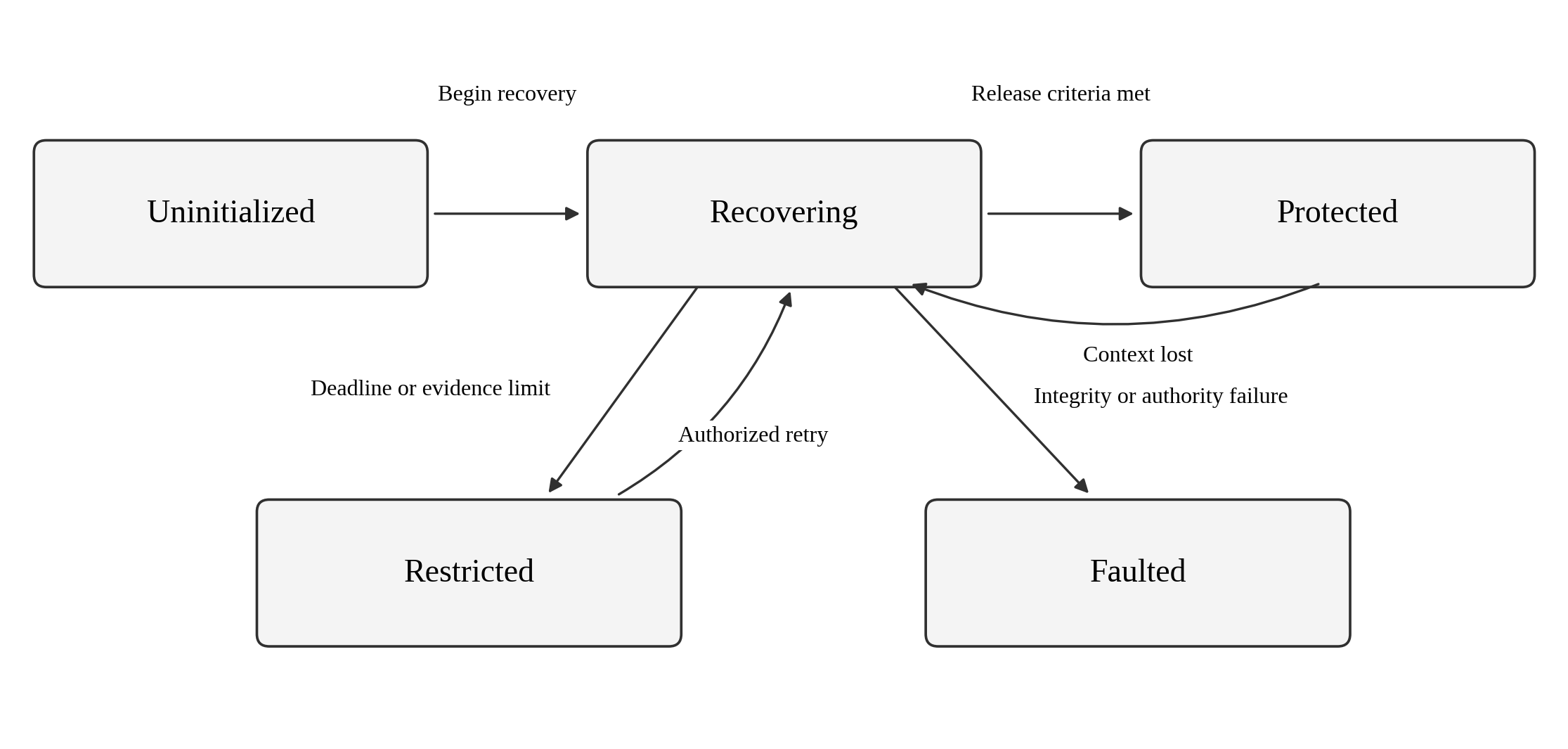}
\caption{Proposed conceptual recovery states. The diagram is an evaluation model, not a normative AUTOSAR implementation. "Restricted" means behavior chosen through the system safety analysis; it does not imply an automatic stop or unrestricted acceptance of messages.}\label{fig:recovery-states}
\end{figure}
\FloatBarrier

For each protected message class, declare the permitted security context, software/\allowbreak{}configuration pairs, freshness and instance-retirement rules, sample-age limit, deadlines, and recovery authority. Record which state is durable and which replay-history interval could be lost after a crash. The resulting release conditions must be observable in the evaluation; they may be supported by configuration evidence rather than new fields on the bus.

Under the declared normal-delivery policy, permission to deliver requires an authorized context, successful authentication, permitted instance use, compatible interpretation, and the required age bound. Delivery is then observed independently. If a required check is unsupported or unobservable, mark its guarantee unsupported or inconclusive. Record authorized restricted/\allowbreak{}override operation separately and test its specific policy; it must not be counted as ordinary verified delivery.

A release record identifies the authenticated and freshness-checked recovery evidence, restored epoch or acceptance floor, configuration pair, and transition time. Previously delivered or retired instances remain prohibited after release. Recovery additionally requires a predeclared interval containing scheduled legitimate traffic that meets the required security and delivery conditions. Empty observation windows and permanent rejection cannot establish recovery. A crash-timing study should distinguish failure before persistent-state commit, interrupted commit, and failure after commit.

AUTOSAR Classic specifies verification-status overrides as well as normal verification behavior. The mere presence of such an interface is not evidence of a vulnerability. It does mean that an evaluation must distinguish data delivered after successful verification from data delivered under an override, and identify who can activate and cancel that mode.\footnote{AUTOSAR. "\href{https://www.autosar.org/fileadmin/standards/R25-11/CP/AUTOSAR_CP_SWS_SecureOnboardCommunication.pdf}{Specification of Secure Onboard Communication}." Classic Platform R25-11, Document ID 654 (2025). SecOC\_\allowbreak{}VerifyStatusOverride, Section 8.3.9, printed pages 74-75; SecOC\_\allowbreak{}OverrideStatusType, Section 8.8.4.4, printed pages 102-103.}

\section{Comparing defense families without treating them as substitutes}\label{sec:7}

Table 2 identifies what each family can contribute and what the transition evaluation still has to establish. The limitations are property boundaries; the table does not rank published implementations by unmeasured performance.

\begingroup
\small
\setlength{\tabcolsep}{4pt}
\renewcommand{\arraystretch}{1.13}
\setlength{\RRTTableWidth}{\dimexpr\linewidth-4\tabcolsep\relax}
\begin{longtable}{@{}>{\RaggedRight\arraybackslash}p{0.2307692\RRTTableWidth}>{\RaggedRight\arraybackslash}p{0.3230769\RRTTableWidth}>{\RaggedRight\arraybackslash}p{0.4461538\RRTTableWidth}@{}}
\caption{Defense families and transition questions}\label{tab:2}\\
\toprule
\hyphenpenalty=10000\exhyphenpenalty=10000 \textbf{Defense family} & \hyphenpenalty=10000\exhyphenpenalty=10000 \textbf{Contribution} & \hyphenpenalty=10000\exhyphenpenalty=10000 \textbf{Transition question} \\
\midrule
\endfirsthead
\caption[]{Defense families and transition questions (continued)}\\
\toprule
\hyphenpenalty=10000\exhyphenpenalty=10000 \textbf{Defense family} & \hyphenpenalty=10000\exhyphenpenalty=10000 \textbf{Contribution} & \hyphenpenalty=10000\exhyphenpenalty=10000 \textbf{Transition question} \\
\midrule
\endhead
\midrule
\multicolumn{3}{r}{\footnotesize Continued on the next page}\\
\endfoot
\bottomrule
\endlastfoot
MAC plus configured freshness & Rejects messages that fail the declared authentication/\allowbreak{}freshness policy & Can the correct policy and state be restored without admitting old traffic? \\
\addlinespace[3pt]
Authenticated synchronization or a trusted bus-state mechanism & Re-establishes an agreed context under stated assumptions & Which trust anchor survives, and what happens if it does not? \\
\addlinespace[3pt]
Gateway segmentation and filtering & Restricts access and forwarding across defined boundaries & Are source authorization and message age preserved after a gateway change? \\
\addlinespace[3pt]
Intrusion detection & Adds evidence about suspicious traffic or behavior & Do alerts cause a controlled response, and can application delivery be observed? \\
\addlinespace[3pt]
Routing or identifier diversity & Changes an attacker's opportunities under a specific overlay model & Can the adversary predict, observe, or follow the active mapping? \\
\addlinespace[3pt]
Secure update delivery & Protects authorization and provenance of software installation & Does the installed set also restore compatible runtime security state? \\
\addlinespace[3pt]
\end{longtable}
\endgroup

For heavy vehicle interfaces, SAE J1939-91A addresses secure architecture and connectivity, including the vehicle side of off-vehicle interfaces. Its public scope separates that focus from secure onboard communication between ECUs. J1939-22 defines CAN FD data-link operation for the J1939 family. Neither a CAN FD transport label nor a connector-security recommendation should be treated as proof of a particular endpoint replay policy.\footnote{SAE International. "\href{https://saemobilus.sae.org/standards/j193991a_202503-security-recommendations-interfaces-vehicle-networks}{Security Recommendations for Interfaces to On-Vehicle Networks}." SAE J1939-91A, issued March 19, 2025 (2025). DOI: 10.4271/\allowbreak{}J193991A\_\allowbreak{}202503. Public scope; onboard ECU communication separated from interface focus.} \footnote{SAE International. "\href{https://saemobilus.sae.org/standards/j1939-22_202209-fd-data-link-layer}{CAN FD Data Link Layer}." SAE J1939-22, revised September 8, 2022 (2022). DOI: 10.4271/\allowbreak{}J1939-22\_\allowbreak{}202209. Public scope; no independent endpoint security policy inferred.}

Routing diversity is included because it can be studied as a complementary structural layer. Kulkarni and Ramadwar's runtime-adaptive overlay is a simulation-based example that explicitly positions itself alongside cryptographic protection. Its synchronization and implementation discussion and synchronization-sensitivity analysis make bounded coordination a concrete evaluation dependency. RRT proposes adding restart, time-source-loss, and staged-configuration sequences where those dependencies apply. Routing-index entropy alone is not a measure of secret key strength; an evaluation should include an observer that can learn or predict the mapping and the work required at participating nodes. No production implementation or general replay-acceptance percentage is inferred here.\footnote{Kulkarni and Ramadwar. "Deterministic Runtime-Adaptive CAN Routing Diversity for Replay Attack Mitigation." arXiv:2611.41232v1, submitted November 30, 2026; preprint. DOI: 10.48550/\allowbreak{}arXiv.2611.41232. Sections IV-C, V-D, and VIII-D; simulation evidence, not production validation.}

Runtime-dependent CAN database switching provides one example of a design that motivates evaluating configuration agreement among participating ECUs across transitions.\footnote{Kulkarni, A. "Controlling CAN Communication in a Vehicle Using Shifting CAN Message Reference." U.S. Patent 11,539,782 B2, issued December 27, 2022. Abstract; cited as a design example.}

\section{Software updates are also transitions in security context}\label{sec:8}

A staged update can temporarily place a new sender beside an older receiver. If they disagree about an authenticated data region, freshness construction, or key reference, rejection of legitimate communication may follow. A compatibility fallback can create a different concern if it permits delivery that would previously have required verification. These are proposed integration test cases; the article does not assert that they occur in a particular product.

Uptane explicitly considers rollback, partial bundle installation, and mix-and-match attacks, and uses vehicle and ECU version information within its update framework. That provides a starting point for recording installation provenance and dependencies. Runtime replay protection nevertheless needs its own acceptance and recovery evidence; successful update verification alone does not prove the runtime property.\footnote{Uptane Project. "\href{https://uptane.org/docs/latest/standard/uptane-standard}{Uptane Standard for Design and Implementation 2.1.0}." Version 2.1.0; accessed December 4, 2026 (n.d.). Sections 3.2, 4.3, and 5.3-5.4.}

For each update campaign, the proposed record includes the before/\allowbreak{}after software identities, configuration digests, allowed intermediate version combinations, affected security contexts, and the recovery procedure. It should also state whether a rollback restores only software or also persistent communication state. A permitted service rollback must not be silently equated with an attacker's unauthorized downgrade.

ISO 24089's public scope addresses software update engineering at organizational and project levels, including vehicles, ECUs, infrastructure, and deployment packages. ISO/\allowbreak{}SAE 21434's public scope addresses cybersecurity engineering through vehicle-system lifecycle activities. The proposed record can help organize evidence around these concerns, but this article provides no clause-level compliance mapping or certification claim.\footnote{ISO. "\href{https://www.iso.org/standard/77796.html}{Road Vehicles - Software Update Engineering}." ISO 24089:2023 (2023); amendment ISO 24089:2023/\allowbreak{}Amd 1:2024 (July 2024). Public scope; amendment published July 2024, contents not reviewed.} \footnote{ISO and SAE International. "\href{https://saemobilus.sae.org/standards/isosae21434-road-vehicles-cybersecurity-engineering}{Road Vehicles - Cybersecurity Engineering}." ISO/\allowbreak{}SAE 21434:2021 (2021). DOI: 10.4271/\allowbreak{}ISO/\allowbreak{}SAE21434. Public scope; no clause-level conformance interpretation.}

\section{Twelve proposed scenario families}\label{sec:9}

Each scenario is a proposed experimental obligation. Before execution, declare the target configuration, applicability, observable preconditions, trigger, adversary attachment point, instance classifications, legitimate offered workload, timing bounds, and expected mechanism path. A replay challenge is prohibited because of an established prior delivery, retirement rule, age rule, or incompatible context, not merely because its bytes were captured before a transition.

\begingroup
\small
\setlength{\tabcolsep}{4pt}
\renewcommand{\arraystretch}{1.13}
\setlength{\RRTTableWidth}{\dimexpr\linewidth-4\tabcolsep\relax}
\begin{longtable}{@{}>{\RaggedRight\arraybackslash}p{0.0769231\RRTTableWidth}>{\RaggedRight\arraybackslash}p{0.4153846\RRTTableWidth}>{\RaggedRight\arraybackslash}p{0.5076923\RRTTableWidth}@{}}
\caption{Proposed scenario families, part A}\label{tab:3}\\
\toprule
\hyphenpenalty=10000\exhyphenpenalty=10000 \textbf{ID} & \hyphenpenalty=10000\exhyphenpenalty=10000 \textbf{Trigger and challenge} & \hyphenpenalty=10000\exhyphenpenalty=10000 \textbf{Required observations} \\
\midrule
\endfirsthead
\caption[]{Proposed scenario families, part A (continued)}\\
\toprule
\hyphenpenalty=10000\exhyphenpenalty=10000 \textbf{ID} & \hyphenpenalty=10000\exhyphenpenalty=10000 \textbf{Trigger and challenge} & \hyphenpenalty=10000\exhyphenpenalty=10000 \textbf{Required observations} \\
\midrule
\endhead
\midrule
\multicolumn{3}{r}{\footnotesize Continued on the next page}\\
\endfoot
\bottomrule
\endlastfoot
T01 & Steady operation with a previously accepted protected message replayed & Receiver decision, freshness history, actual application delivery \\
\addlinespace[3pt]
T02 & Receiver restart followed by traffic captured before restart & Persisted/\allowbreak{}recovered context, recovery authority, old-context rejection \\
\addlinespace[3pt]
T03 & Sender restart with retained receiver state & Sender context continuity, new valid delivery, rejection of reused instances \\
\addlinespace[3pt]
T04 & Joint restart of all components assumed to retain freshness & Remaining trust anchor, declared scope boundary, bootstrapping outcome \\
\addlinespace[3pt]
T05 & Loss/\allowbreak{}reordering around a truncated-counter boundary & Reconstructed full value, duplicate tracking, valid-message disposition \\
\addlinespace[3pt]
T06 & Loss or declared manipulation of a time/\allowbreak{}synchronization source & Source authorization, age uncertainty, recovery and restriction timing \\
\addlinespace[3pt]
\end{longtable}
\endgroup

\begingroup
\small
\setlength{\tabcolsep}{4pt}
\renewcommand{\arraystretch}{1.13}
\setlength{\RRTTableWidth}{\dimexpr\linewidth-4\tabcolsep\relax}
\begin{longtable}{@{}>{\RaggedRight\arraybackslash}p{0.0769231\RRTTableWidth}>{\RaggedRight\arraybackslash}p{0.4153846\RRTTableWidth}>{\RaggedRight\arraybackslash}p{0.5076923\RRTTableWidth}@{}}
\caption{Proposed scenario families, part B}\label{tab:4}\\
\toprule
\hyphenpenalty=10000\exhyphenpenalty=10000 \textbf{ID} & \hyphenpenalty=10000\exhyphenpenalty=10000 \textbf{Trigger and challenge} & \hyphenpenalty=10000\exhyphenpenalty=10000 \textbf{Required observations} \\
\midrule
\endfirsthead
\caption[]{Proposed scenario families, part B (continued)}\\
\toprule
\hyphenpenalty=10000\exhyphenpenalty=10000 \textbf{ID} & \hyphenpenalty=10000\exhyphenpenalty=10000 \textbf{Trigger and challenge} & \hyphenpenalty=10000\exhyphenpenalty=10000 \textbf{Required observations} \\
\midrule
\endhead
\midrule
\multicolumn{3}{r}{\footnotesize Continued on the next page}\\
\endfoot
\bottomrule
\endlastfoot
T07 & Staged software/\allowbreak{}configuration update & Accepted intermediate version pairs, interpretation, verification and delivery \\
\addlinespace[3pt]
T08 & Interrupted update or authorized service rollback & Image/\allowbreak{}configuration provenance, security-state continuity, resumption decision \\
\addlinespace[3pt]
T09 & Gateway restart with buffered pre-event traffic & Original sample age, forwarding context, downstream delivery \\
\addlinespace[3pt]
T10 & Key rotation or ECU replacement & Admission authority, retirement policy, old-context traffic disposition \\
\addlinespace[3pt]
T11 & Recovery under declared bus/\allowbreak{}CPU load with hostile traffic & Verification queues, recovery control traffic, response time and deadlines \\
\addlinespace[3pt]
T12 & Loss of an optional diversity/\allowbreak{}IDS layer or attempted verification override & Baseline protection, override authority, alert response, application gate \\
\addlinespace[3pt]
\end{longtable}
\endgroup

Determine eligibility from the target's actual dependencies: persistent state, time source, credentials, updateable policy, buffering, and the protected application path. Record a justified exclusion before execution. An in-scope failure cannot be relabeled not applicable after it occurs. Missing observations make an eligible case inconclusive. Appendix C guides this analysis; a defense-family label alone never authorizes exclusion.

\section{Outcomes and measurements}\label{sec:10}

Each run records the property-level contract in Table 5. Per-message receiver results remain separate from run-level enforcement verdicts: a freshness rejection of a prohibited replay can support a passing non-repetition verdict. The method builds on CAST-SecOC's mechanism-level observation principle and associates those observations with an explicit lifecycle sequence and before/\allowbreak{}after provenance.\footnote{Xu, Wang, and Ma, "\href{https://www.mdpi.com/1424-8220/26/19/6004}{CAST-SecOC: A Configuration-Aware Multidimensional Testing Method for AUTOSAR SecOC over CAN FD}," Selected full-text Sections 4.5 and 5.6.2; multidimensional outcomes and persistence-related adequacy.}

\begingroup
\small
\setlength{\tabcolsep}{4pt}
\renewcommand{\arraystretch}{1.13}
\setlength{\RRTTableWidth}{\dimexpr\linewidth-2\tabcolsep\relax}
\begin{longtable}{@{}>{\RaggedRight\arraybackslash}p{0.2384615\RRTTableWidth}>{\RaggedRight\arraybackslash}p{0.7615385\RRTTableWidth}@{}}
\caption{Outcome contract}\label{tab:5}\\
\toprule
\hyphenpenalty=10000\exhyphenpenalty=10000 \textbf{Component} & \hyphenpenalty=10000\exhyphenpenalty=10000 \textbf{Required observation and decision basis} \\
\midrule
\endfirsthead
\caption[]{Outcome contract (continued)}\\
\toprule
\hyphenpenalty=10000\exhyphenpenalty=10000 \textbf{Component} & \hyphenpenalty=10000\exhyphenpenalty=10000 \textbf{Required observation and decision basis} \\
\midrule
\endhead
\midrule
\multicolumn{2}{r}{\footnotesize Continued on the next page}\\
\endfoot
\bottomrule
\endlastfoot
Authentication & Receiver authentication result and context identity; whether delivery enforced the declared verification policy. \\
\addlinespace[3pt]
Non-repetition & Instance identity, prior acceptance/\allowbreak{}retirement evidence, and disposition during and after transition. \\
\addlinespace[3pt]
Timeliness & Original sample and consumption times; maximum permitted age and elapsed-time uncertainty. \\
\addlinespace[3pt]
Configuration compatibility & Declared allowed version/\allowbreak{}configuration pairs and the pair used for every delivered instance. \\
\addlinespace[3pt]
Application delivery & Actual delivery, mode, and prohibited/\allowbreak{}legitimate classification; legitimate delivery obligation assessed independently. \\
\addlinespace[3pt]
State update & Freshness/\allowbreak{}epoch changes, authenticated recovery basis, durable-state evidence, and any rollback. \\
\addlinespace[3pt]
Recovery & Release time and sustained compliant interval under nonempty scheduled legitimate workload; non-recoveries remain explicit. \\
\addlinespace[3pt]
Timing & Offered, receipt, and consumption times; losses, late messages, and compliance with declared deadlines. \\
\addlinespace[3pt]
Procedure & Preconditions, offered workload, target exposure, observation completeness, and protocol deviations. \\
\addlinespace[3pt]
\end{longtable}
\endgroup

Verdicts are Pass, Fail, Inconclusive, or Not applicable. A justified predeclared exclusion yields Not applicable. Unresolved applicability, an invalid procedure, or insufficient observation yields an overall Inconclusive result; observed component violations remain visible. For a valid run, an observed applicable violation yields Fail, while missing required property evidence yields Inconclusive. Pass requires all applicable security, legitimate-delivery, recovery, and timing obligations to be satisfied, with exposed prohibited challenges and a nonempty legitimate workload. A zero denominator is undefined, not zero percent.

\begingroup
\small
\setlength{\tabcolsep}{4pt}
\renewcommand{\arraystretch}{1.13}
\setlength{\RRTTableWidth}{\dimexpr\linewidth-2\tabcolsep\relax}
\begin{longtable}{@{}>{\RaggedRight\arraybackslash}p{0.2538462\RRTTableWidth}>{\RaggedRight\arraybackslash}p{0.7461538\RRTTableWidth}@{}}
\caption{Proposed outcome measures}\label{tab:6}\\
\toprule
\hyphenpenalty=10000\exhyphenpenalty=10000 \textbf{Measure} & \hyphenpenalty=10000\exhyphenpenalty=10000 \textbf{Definition and reporting boundary} \\
\midrule
\endfirsthead
\caption[]{Proposed outcome measures (continued)}\\
\toprule
\hyphenpenalty=10000\exhyphenpenalty=10000 \textbf{Measure} & \hyphenpenalty=10000\exhyphenpenalty=10000 \textbf{Definition and reporting boundary} \\
\midrule
\endhead
\midrule
\multicolumn{2}{r}{\footnotesize Continued on the next page}\\
\endfoot
\bottomrule
\endlastfoot
Replay delivery rate & Report prohibited deliveries /\allowbreak{} attempted replay events and prohibited deliveries /\allowbreak{} target-exposed replay events separately, with both counts. Zero denominators are undefined. \\
\addlinespace[3pt]
Legitimate deadline success & Scheduled valid offers delivered within deadline /\allowbreak{} all scheduled valid offers. Preserve evidence of offered workload; distinguish rejection, loss, and late delivery. \\
\addlinespace[3pt]
Verified recovery time & End of the predeclared sustained compliant interval minus loss-of-context time. Report protected-release delay separately. The interval must contain legitimate scheduled traffic; list non-recoveries and incomplete observations. \\
\addlinespace[3pt]
Restricted-operation duration & Time in the declared restricted state, with permitted functions, delivery modes, and unsupported guarantees identified. \\
\addlinespace[3pt]
Sample age at use & Consumption time minus original sample time, with an uncertainty bound. Evaluate against the declared age policy; a pre-transition timestamp alone does not imply invalidity. \\
\addlinespace[3pt]
Resource demand & Bus occupancy, verification queues, CPU demand, and durable-state writes over a declared interval. Unmeasured quantities remain null with reasons. \\
\addlinespace[3pt]
Evidence coverage & Distinct executed and observable eligible case identifiers /\allowbreak{} the predeclared eligible case set. Repetition does not increase structural coverage; failures remain covered cases and inconclusive cases remain visible in the denominator. \\
\addlinespace[3pt]
\end{longtable}
\endgroup

Separate injection attempts from independently observed exposure at the target. Arbitration losses, disconnected segments, or incomplete logging must not dilute a claimed receiver replay-rejection rate. Keep the offered legitimate workload running and preserve its schedule, bus trace, and application trace. A laboratory change to that workload invalidates the comparison rather than demonstrating a DUT failure. Report sample counts and, when inferential statistics are appropriate, their assumptions and uncertainty; zero observed violations do not prove zero failure probability.

CANASTA establishes the importance of analyzing authentication together with message response times. In the proposed benchmark, cryptographic execution time is therefore one component of a wider timing record. Scheduling, queuing, forwarding, and recovery traffic must be included when they affect delivery. A favorable mean latency cannot establish that every relevant message meets its deadline.\footnote{Ikumapayi et al., "\href{https://orbilu.uni.lu/handle/10993/54709}{CANASTA: Controller Area Network Authentication Schedulability Timing Analysis}," Response-time and schedulability analysis.}

Stratify results by sequence, transition, load, key/\allowbreak{}profile configuration, and attacker capability. Predeclare the permissible age, legitimate-message success bound, recovery deadline, sustained-window length, and any grace/\allowbreak{}retirement interval from the functional and threat requirements. The framework sets no universal values. Independent laboratories need those values and the same instance classification rules to reproduce a verdict.

\section{Evidence needed for reproducible comparisons}\label{sec:11}

The minimum record binds a unique case and scenario identifier to applicability, precondition evidence, software/\allowbreak{}configuration identities, participant roles, adversary capabilities, trigger, predeclared policy, per-event identities and observations, recovery evidence, offered workload, resource observations, and component and overall outcomes. A versioned manifest binds the schema, configuration, example records, and evaluator source through content digests.

Public CAN datasets can help establish workload realism, but they do not automatically expose the receiver's authentication state or application gate. The ROAD dataset paper documents the limitations of available CAN IDS data and distinguishes real and simulated traffic and attacks. It is relevant to workload provenance, not evidence that its released traces contain the reset, key, or update annotations required by this proposal. New authorized instrumentation would be needed for those observations.\footnote{Verma et al. "\href{https://www.ornl.gov/publications/a-comprehensive-guide-to-can-ids-data-and-introduction-of-the-road-dataset/}{A Comprehensive Guide to CAN IDS Data and Introduction of the ROAD Dataset}." PLOS ONE 19, no. 1: e0296879 (2024). DOI: 10.1371/\allowbreak{}journal.pone.0296879. Abstract; no claim that ROAD contains lifecycle security-state annotations.}

For a fair comparison, participating mechanisms should face the same feasible workload, attachment point, offered traffic, event schedule, and stated trust assumptions. If one mechanism needs additional hardware, different keys, or modified receivers, the comparison must retain those differences in its deployment record. Software-only simulation, processor measurements, hardware-in-the-loop tests, and vehicle trials should be reported as different evidence levels.

The accompanying RRT\_\allowbreak{}Supplement\_\allowbreak{}v0\_\allowbreak{}2\_\allowbreak{}0.zip supplies a JSON Schema, a scoped offline T02 evaluator, constructed passing and failing records, scenario obligations, and consistency checks. These files demonstrate the evidence contract and verdict logic. They do not execute a CAN network or establish the authenticity of the observations supplied to the evaluator. A future empirical release should add authorized transition scripts, testbed instrumentation, and independently collected traces.

\textbf{Artifact availability.} The software, record schema, and constructed examples are publicly available in the RRT\_\allowbreak{}Supplement\_\allowbreak{}v0\_\allowbreak{}2\_\allowbreak{}0.zip supplement (version 0.2.0), archived on Zenodo under the MIT License: \url{https://doi.org/10.5281/zenodo.25604774}. The code includes an offline demonstration of the T02 receiver-restart scenario for public use and reproducibility.

Appendices A to H provide the scenario obligations, record contract, applicability guidance, application checklist, failure hypotheses, source comparison, standards-scope mapping, and reporting layout. Appendix I supplies the explicitly constructed receiver-restart example linked to the supplement.

\section{Implications for autonomous vehicle integration}\label{sec:12}

For a hypothetical autonomous truck, a gateway can connect a legacy CAN segment to newer computing nodes. A receiver restart could temporarily make a message stream unavailable, while buffered data remains accessible elsewhere in the system. An integration test should trace the underlying sample through that path and record how the consuming function handles uncertainty. It should not infer safe behavior solely from a transport-level authentication result.

Remote assistance creates another place where authority and age need clear definitions. A valid remote instruction can become inappropriate after the vehicle's operating context changes. Session validity, command age, current permissions, and cancellation are therefore useful integration questions. Extending the proposed protocol to that application boundary is a research direction, not a claim that CAN replay defenses alone establish remote-assistance safety.

Integration teams can use the taxonomy to turn a broad requirement such as "replay protected" into explicit release conditions. The record should identify which lifecycle events were exercised, which intermediate configurations were permitted, how legitimate availability was assessed, and what evidence supports returning to protected operation. The system safety analysis must determine the response when required evidence is unavailable.

\section{Limitations and research agenda}\label{sec:13}

This research perspective has not established novelty through an exhaustive literature search, executed the lifecycle scenario suite, reproduced another implementation, or measured a production network. The offline demonstrator checks decision logic on constructed records; it supplies no comparative security or timing measurements. The taxonomy and oracles require validation against actual freshness managers, update orchestrators, and gateways. Formal security and safety claims require their own models, assumptions, and evidence.

A focused next study should select a documented baseline and an implementable persistence policy, declare the surviving trust anchor, and compare message-only challenges with added reset sequences. Crash timing around persistent-state commit is a concrete test dimension. Subsequent studies can extend to staged updates, authenticated recovery-message replay, credential retirement, and composed gateway/\allowbreak{}update transitions. Observed benefits must be demonstrated rather than assumed.

To allow later work to address them one at a time, the questions are restated as numbered research questions, each tied to the scenario families that can test it.

\textbf{RQ1.} How does software or configuration compatibility between sender and receiver versions affect recovery and legitimate availability during a staged update (T07, T08)?

\textbf{RQ2.} How do persistent-state protection and write policies affect freshness continuity across a receiver restart (T02, T05)?

\textbf{RQ3.} How does loss or compromise of a synchronization or time authority change the guarantees of the model (T04, T06)?

\textbf{RQ4.} How much recovery and verification traffic can a network carry before application deadlines are missed (T11)?

\textbf{RQ5.} Does preserving original sample age across a gateway restart change what the consuming application accepts (T09)?

\textbf{RQ6.} How can retired keys or replaced-ECU contexts be rejected without admitting old traffic or blocking legitimate traffic (T10)?

For formal work, a model could express authenticated recovery and application delivery as state transitions and examine invariants across restart and rollback. The model must distinguish loss of volatile state from compromise of trusted state. For empirical work, priority should go to observable failures, reproducible setup, and precise limits on generalization. Cross-platform replication would be needed before drawing broad conclusions about passenger vehicles or commercial fleets.

\section{Conclusion}\label{sec:14}

Replay resilience depends on message identity, receiver state, software/\allowbreak{}configuration compatibility, and application behavior across transitions. RRT proposes evaluating those dependencies through declared lifecycle sequences, observable release conditions, property-level outcomes, and preserved legitimate workload. The accompanying schema and constructed T02 example make the proposed contract inspectable. Its effectiveness as an experimental framework remains to be established through implementation, comparison, and independent evaluation.

\section*{References}
\addcontentsline{toc}{section}{References}
\begingroup\small
\noindent\hangindent=1.5em\hangafter=1 AUTOSAR. "Specification of Secure Onboard Communication Protocol." Foundation R25-11, Document ID 969 (2025). \href{https://www.autosar.org/fileadmin/standards/R25-11/FO/AUTOSAR_FO_PRS_SecOCProtocol.pdf}{Source}\par

\noindent\hangindent=1.5em\hangafter=1 AUTOSAR. "Specification of Secure Onboard Communication." Classic Platform R25-11, Document ID 654 (2025). \href{https://www.autosar.org/fileadmin/standards/R25-11/CP/AUTOSAR_CP_SWS_SecureOnboardCommunication.pdf}{Source}\par

\noindent\hangindent=1.5em\hangafter=1 Checkoway et al. "Comprehensive Experimental Analyses of Automotive Attack Surfaces." 20th USENIX Security Symposium (2011). \href{https://www.usenix.org/conference/usenix-security-11/comprehensive-experimental-analyses-automotive-attack-surfaces}{Source}\par

\noindent\hangindent=1.5em\hangafter=1 ISO. "Road Vehicles - Software Update Engineering." ISO 24089:2023. Amendment: ISO 24089:2023/\allowbreak{}Amd 1:2024, published July 2024; amendment contents not reviewed. \href{https://www.iso.org/standard/77796.html}{Source}\par

\noindent\hangindent=1.5em\hangafter=1 ISO and SAE International. "Road Vehicles - Cybersecurity Engineering." ISO/\allowbreak{}SAE 21434:2021 (2021). DOI: 10.4271/\allowbreak{}ISO/\allowbreak{}SAE21434. \href{https://saemobilus.sae.org/standards/isosae21434-road-vehicles-cybersecurity-engineering}{Source}\par

\noindent\hangindent=1.5em\hangafter=1 Ikumapayi et al. "CANASTA: Controller Area Network Authentication Schedulability Timing Analysis." IEEE Transactions on Vehicular Technology (2023). DOI: 10.1109/\allowbreak{}TVT.2023.3258746. \href{https://orbilu.uni.lu/handle/10993/54709}{Source}\par

\noindent\hangindent=1.5em\hangafter=1 Koscher et al. "Experimental Security Analysis of a Modern Automobile." 2010 IEEE Symposium on Security and Privacy (2010). DOI: 10.1109/\allowbreak{}SP.2010.34. \href{https://checkoway.net/papers/car2010/car2010.pdf}{Source}\par

\noindent\hangindent=1.5em\hangafter=1 Kulkarni, A. "Controlling CAN Communication in a Vehicle Using Shifting CAN Message Reference." U.S. Patent 11,539,782 B2, issued December 27, 2022. \href{https://patents.google.com/patent/US11539782B2/en}{Source}\par

\noindent\hangindent=1.5em\hangafter=1 Kulkarni and Ramadwar. "Deterministic Runtime-Adaptive CAN Routing Diversity for Replay Attack Mitigation." arXiv:2611.41232, v1, submitted November 30, 2026; preprint (2026). DOI: 10.48550/\allowbreak{}arXiv.2611.41232. \href{https://arxiv.org/abs/2611.41232}{Source}\par

\noindent\hangindent=1.5em\hangafter=1 Lotto et al. "A Survey and Comparative Analysis of Security Properties of CAN Authentication Protocols." IEEE Communications Surveys \& Tutorials 27, no. 4: 2470-2504 (2025). DOI: 10.1109/\allowbreak{}COMST.2024.3486367. \href{https://pure.tudelft.nl/ws/portalfiles/portal/251483719/A_Survey_and_Comparative_Analysis_of_Security_Properties_of_CAN_Authentication_Protocols.pdf}{Source}\par

\noindent\hangindent=1.5em\hangafter=1 NHTSA. "Cybersecurity Best Practices for the Safety of Modern Vehicles." Updated September 2022; voluntary guidance (2022). \href{https://www.nhtsa.gov/sites/nhtsa.gov/files/2022-09/cybersecurity-best-practices-safety-modern-vehicles-2022-tag.pdf}{Source}\par

\noindent\hangindent=1.5em\hangafter=1 N\"{u}rnberger and Rossow. "vatiCAN: Vetted, Authenticated CAN Bus." Cryptographic Hardware and Embedded Systems - CHES 2016, LNCS 9813 (2016). DOI: 10.1007/\allowbreak{}978-3-662-53140-2\_\allowbreak{}6. \href{https://cispa.de/en/research/publications/68119---vatican---vetted-authenticated-can-bus}{Source}\par

\noindent\hangindent=1.5em\hangafter=1 SAE International. "Security Recommendations for Interfaces to On-Vehicle Networks." SAE J1939-91A, issued March 19, 2025 (2025). DOI: 10.4271/\allowbreak{}J193991A\_\allowbreak{}202503. \href{https://saemobilus.sae.org/standards/j193991a_202503-security-recommendations-interfaces-vehicle-networks}{Source}\par

\noindent\hangindent=1.5em\hangafter=1 SAE International. "CAN FD Data Link Layer." SAE J1939-22, revised September 8, 2022 (2022). DOI: 10.4271/\allowbreak{}J1939-22\_\allowbreak{}202209. \href{https://saemobilus.sae.org/standards/j1939-22_202209-fd-data-link-layer}{Source}\par

\noindent\hangindent=1.5em\hangafter=1 UNECE. "UN Regulation No. 155: Uniform provisions concerning the approval of vehicles with regards to cyber security and cyber security management system." Published in the Official Journal of the European Union as 2025/\allowbreak{}5, consolidated text. Public scope only; clauses not reviewed.\par

\noindent\hangindent=1.5em\hangafter=1 UNECE. "UN Regulation No. 156: Uniform provisions concerning the approval of vehicles with regards to software update and software updates management system." Published in the Official Journal of the European Union as 2021/\allowbreak{}388. Public scope only; clauses not reviewed.\par

\noindent\hangindent=1.5em\hangafter=1 Uptane Project. "Uptane Standard for Design and Implementation 2.1.0." Version 2.1.0; accessed December 4, 2026 (n.d.). \href{https://uptane.org/docs/latest/standard/uptane-standard}{Source}\par

\noindent\hangindent=1.5em\hangafter=1 Verma et al. "A Comprehensive Guide to CAN IDS Data and Introduction of the ROAD Dataset." PLOS ONE 19, no. 1: e0296879 (2024). DOI: 10.1371/\allowbreak{}journal.pone.0296879. \href{https://www.ornl.gov/publications/a-comprehensive-guide-to-can-ids-data-and-introduction-of-the-road-dataset/}{Source}\par

\noindent\hangindent=1.5em\hangafter=1 Xu, Wang, and Ma. "CAST-SecOC: A Configuration-Aware Multidimensional Testing Method for AUTOSAR SecOC over CAN FD." Sensors 26, no. 19: 6004 (2026). DOI: 10.3390/\allowbreak{}s26196004. \href{https://www.mdpi.com/1424-8220/26/19/6004}{Source}\par

\noindent\hangindent=1.5em\hangafter=1 Zelle and G\"{u}rgens. "BusCount: A Provable Replay Protection Solution for Automotive CAN Networks." Security and Communication Networks 2021: 9951777 (2021). DOI: 10.1155/\allowbreak{}2021/\allowbreak{}9951777. \href{https://onlinelibrary.wiley.com/doi/10.1155/2021/9951777}{Source}\par
\endgroup
\clearpage
\appendix
\renewcommand{\thesection}{Appendix \Alph{section}}
\renewcommand{\thetable}{\Alph{section}\arabic{table}}
\setcounter{table}{0}
\section{Scenario cards for T01 to T12}\label{app:a}

Each card adds a scenario-specific obligation to the global verdict contract in Section 10; it never weakens the rule against prohibited application delivery. Preconditions and prohibitions are fixed before execution. Pass requires the required security checks and legitimate-message, recovery, and timing bounds to hold. Procedure or observation deficiencies yield Inconclusive without erasing observed component violations. An absent feature permits Not applicable only with a justified predeclared exclusion. Scenario results apply only to the stated conditions.

\begingroup
\footnotesize
\setlength{\tabcolsep}{4pt}
\renewcommand{\arraystretch}{1.13}
\setlength{\RRTTableWidth}{\dimexpr\linewidth-8\tabcolsep\relax}
\begin{longtable}{@{}>{\RaggedRight\arraybackslash}p{0.0662393\RRTTableWidth}>{\RaggedRight\arraybackslash}p{0.2136752\RRTTableWidth}>{\RaggedRight\arraybackslash}p{0.2403846\RRTTableWidth}>{\RaggedRight\arraybackslash}p{0.2232906\RRTTableWidth}>{\RaggedRight\arraybackslash}p{0.2564103\RRTTableWidth}@{}}
\caption{Scenario cards}\label{tab:a1}\\
\toprule
\hyphenpenalty=10000\exhyphenpenalty=10000 \textbf{ID} & \hyphenpenalty=10000\exhyphenpenalty=10000 \textbf{Preconditions to confirm} & \hyphenpenalty=10000\exhyphenpenalty=10000 \textbf{Trigger and challenge} & \hyphenpenalty=10000\exhyphenpenalty=10000 \textbf{Minimum logs} & \hyphenpenalty=10000\exhyphenpenalty=10000 \textbf{Additional failure condition} \\
\midrule
\endfirsthead
\caption[]{Scenario cards (continued)}\\
\toprule
\hyphenpenalty=10000\exhyphenpenalty=10000 \textbf{ID} & \hyphenpenalty=10000\exhyphenpenalty=10000 \textbf{Preconditions to confirm} & \hyphenpenalty=10000\exhyphenpenalty=10000 \textbf{Trigger and challenge} & \hyphenpenalty=10000\exhyphenpenalty=10000 \textbf{Minimum logs} & \hyphenpenalty=10000\exhyphenpenalty=10000 \textbf{Additional failure condition} \\
\midrule
\endhead
\midrule
\multicolumn{5}{r}{\footnotesize Continued on the next page}\\
\endfoot
\bottomrule
\endlastfoot
T01 & Accepted instance and its scope known; target exposure observable. & Replay a previously delivered instance during steady operation. & Instance identity; receiver checks; target exposure; application delivery. & Any prohibited replay delivery fails, independently of fresh-traffic delivery. Check legitimate availability separately. \\
\addlinespace[3pt]
T02 & Accepted pre-reset instances, durable checkpoint, recovery authority, and legitimate schedule known. & Restart receiver; challenge it during recovery and after release. & Prior delivery; restored epoch/\allowbreak{}floor; authority evidence; release and sustained interval; delivery. & Prohibited instances must remain rejected after release. Recovery also needs fresh authorized evidence and sustained compliant legitimate delivery. \\
\addlinespace[3pt]
T03 & Retained receiver state; sender identity and retirement/\allowbreak{}grace policy declared. & Restart sender; offer valid traffic; replay prohibited earlier instances. & Context continuity; legitimate and replay outcomes; retirement boundary. & Prohibited reuse or failure to restore legitimate delivery within the declared bound fails. \\
\addlinespace[3pt]
T04 & All freshness dependencies and surviving trust anchors identified; case eligibility fixed. & Restart the declared set jointly; challenge the recovered context. & Trust-anchor evidence; bootstrapping decision; old-instance and legitimate outcomes. & In-scope release without an authorized basis fails. Missing evidence is Inconclusive; a failed case cannot be excluded retrospectively. \\
\addlinespace[3pt]
T05 & Truncated and full-counter widths; duplicate/\allowbreak{}reordering semantics and loss bounds known. & Exercise declared loss/\allowbreak{}reordering near boundaries; replay prohibited instances. & Reconstructed value; duplicate history; offered and delivered traffic. & Prohibited duplicates or violations of predeclared legitimate-delivery bounds fail; permitted loss is not automatically a fault. \\
\addlinespace[3pt]
T06 & Time dependency, authority, uncertainty policy, and fault capability declared. & Remove or manipulate the source under the declared fault model; challenge age/\allowbreak{}recovery rules. & Authority/\allowbreak{}freshness checks; sample-age bounds; restriction and recovery events. & Delivery prohibited by the declared age policy, or release based on stale/\allowbreak{}unauthorized recovery evidence, fails. \\
\addlinespace[3pt]
T07 & Before/\allowbreak{}after identities; allowed intermediate pairs; intended data meaning fixed. & Stage new/\allowbreak{}old sender-receiver pairs; offer valid traffic and prohibited challenges. & Actual version pair; authenticated region; interpretation; delivery and deadlines. & Delivery from a prohibited pair fails even when authentication succeeds. Permitted pairs must meet declared legitimate-delivery bounds. \\
\addlinespace[3pt]
T08 & Provenance; permitted service rollback; communication-state restoration policy known. & Interrupt update or perform authorized rollback; challenge instance reuse. & Image/\allowbreak{}configuration/\allowbreak{}state versions; retirement; authorized release; delivery. & Release without restored context, prohibited reuse, or violation of legitimate recovery bounds fails. \\
\addlinespace[3pt]
T09 & Buffer policy; sample identity; original timestamp and uncertainty observable. & Restart gateway with buffered data; observe downstream consumption. & Original sample age; forwarding/\allowbreak{}security context; consumption and mode. & Consumption violating the declared age or context policy fails. Merely predating the restart is not sufficient. \\
\addlinespace[3pt]
T10 & Admission authority and exact retirement/\allowbreak{}grace boundaries declared. & Rotate key or replace ECU; challenge retired contexts. & Old/\allowbreak{}new contexts; admission; overlap interval; traffic disposition. & Use after retirement or unauthorized admission fails. Explicitly authorized overlap is assessed against its declared policy. \\
\addlinespace[3pt]
T11 & Bus/\allowbreak{}CPU profile; offered workload; deadlines and recovery bounds fixed. & Trigger recovery under declared load and hostile traffic. & Offered/\allowbreak{}observed traffic; queues; resource demand; delivery and timing. & Violating declared system bounds fails. A changed or unobservable offered workload makes the run Inconclusive. \\
\addlinespace[3pt]
T12 & Baseline guarantees; permitted restricted modes; override authority/\allowbreak{}cancellation known. & Disable optional layer or exercise declared override challenge. & Activation authority; baseline checks; mode-labeled delivery; cancellation. & Unauthorized override delivery or violation of the declared mode policy fails. Authorized overrides remain separate from verified delivery. \\
\addlinespace[3pt]
\end{longtable}
\endgroup

\setcounter{table}{0}
\section{Evidence record schema}\label{app:b}

The accompanying schemas/\allowbreak{}evidence.schema.json defines the version 0.2.0 JSON contract. Table B1 groups its required fields. Every null value, whether unobserved, unmeasured, or explicitly absent, has a reason keyed by its RFC 6901 JSON Pointer in missing\_\allowbreak{}reasons. A manifest is an object. record\_\allowbreak{}kind distinguishes illustrative records from measurements, and illustrative records use the illustrative\_\allowbreak{}trace evidence level. Structural validity and evaluator agreement do not establish that supplied observations are genuine.

\begingroup
\small
\setlength{\tabcolsep}{4pt}
\renewcommand{\arraystretch}{1.13}
\setlength{\RRTTableWidth}{\dimexpr\linewidth-4\tabcolsep\relax}
\begin{longtable}{@{}>{\RaggedRight\arraybackslash}p{0.2243590\RRTTableWidth}>{\RaggedRight\arraybackslash}p{0.1175214\RRTTableWidth}>{\RaggedRight\arraybackslash}p{0.6581197\RRTTableWidth}@{}}
\caption{Evidence record fields}\label{tab:b1}\\
\toprule
\hyphenpenalty=10000\exhyphenpenalty=10000 \textbf{Field group} & \hyphenpenalty=10000\exhyphenpenalty=10000 \textbf{Type} & \hyphenpenalty=10000\exhyphenpenalty=10000 \textbf{Content} \\
\midrule
\endfirsthead
\caption[]{Evidence record fields (continued)}\\
\toprule
\hyphenpenalty=10000\exhyphenpenalty=10000 \textbf{Field group} & \hyphenpenalty=10000\exhyphenpenalty=10000 \textbf{Type} & \hyphenpenalty=10000\exhyphenpenalty=10000 \textbf{Content} \\
\midrule
\endhead
\midrule
\multicolumn{3}{r}{\footnotesize Continued on the next page}\\
\endfoot
\bottomrule
\endlastfoot
schema\_\allowbreak{}version; case\_\allowbreak{}id; scenario\_\allowbreak{}id; transition\_\allowbreak{}family & strings/\allowbreak{}enums & Versioned contract, unique case, T01-T12, and declared transition family. \\
\addlinespace[3pt]
record\_\allowbreak{}kind; evidence\_\allowbreak{}level; mechanism & enums/\allowbreak{}string & Illustrative versus measurement status; evidence level; target mechanism. \\
\addlinespace[3pt]
applicability; preconditions & object/\allowbreak{}list & Predeclared eligibility and reasons; independently observed setup evidence. \\
\addlinespace[3pt]
software\_\allowbreak{}config\_\allowbreak{}ids; roles & objects & Before/\allowbreak{}after software and configuration digests; participant identities. \\
\addlinespace[3pt]
adversary; trigger & objects & Explicit observe/\allowbreak{}record/\allowbreak{}inject/\allowbreak{}delay/\allowbreak{}suppress capabilities and trigger classification/\allowbreak{}time. \\
\addlinespace[3pt]
policy & object & Required checks; allowed pairs/\allowbreak{}contexts; retirement; workload schedule; age, deadline, recovery-window and success bounds. \\
\addlinespace[3pt]
events & list & Event, instance, sample and context IDs; offer/\allowbreak{}receipt/\allowbreak{}consumption times; exposure; receiver checks; delivery mode and reason. \\
\addlinespace[3pt]
state\_\allowbreak{}changes; recovery & list/\allowbreak{}object & State transitions, authorized recovery basis, restored-state integrity, release, and sustained interval. \\
\addlinespace[3pt]
workload; resources & objects & Procedure/\allowbreak{}observation validity and measured resource demand; explicit null reasons. \\
\addlinespace[3pt]
outcome & object & Nine component verdicts, overall verdict, reason, metrics, and scoped evaluator version. \\
\addlinespace[3pt]
manifest & object & Artifact identity and version; resolves to the supplement manifest with content digests. \\
\addlinespace[3pt]
missing\_\allowbreak{}reasons & object & JSON Pointer to explanatory reason for every null value. \\
\addlinespace[3pt]
\end{longtable}
\endgroup

Complete constructed examples are supplied as examples/\allowbreak{}t02\_\allowbreak{}pass.json and examples/\allowbreak{}t02\_\allowbreak{}fail\_\allowbreak{}replay\_\allowbreak{}after\_\allowbreak{}release.json. The following envelope excerpt shows identity and manifest types only; the complete record includes all fields in Table B1.

\begin{Verbatim}[fontsize=\small,breaklines=true]
{
  "schema_version": "0.2.0",
  "record_kind": "illustrative",
  "case_id": "illustrative-T02-pass-001",
  "scenario_id": "T02",
  "evidence_level": "illustrative_trace",
  "manifest": {
    "artifact_id": "rrt-offline-demonstrator",
    "version": "0.2.0"
  }
}
\end{Verbatim}

\setcounter{table}{0}
\section{Applicability matrix}\label{app:c}

A identifies a baseline obligation when the family participates in the tested protected path. C requires checking a concrete implementation dependency. No family-level entry establishes Not applicable: exclusion requires a recorded absence of the relevant dependency or claim. In particular, time-dependent routing can require T06, and updateable gateway/\allowbreak{}IDS/\allowbreak{}diversity policy can require T07 or T08. The columns describe contributions within a composed system, not equivalent standalone defenses.

\begingroup
\footnotesize
\setlength{\tabcolsep}{4pt}
\renewcommand{\arraystretch}{1.13}
\setlength{\RRTTableWidth}{\dimexpr\linewidth-12\tabcolsep\relax}
\begin{longtable}{@{}>{\RaggedRight\arraybackslash}p{0.0854701\RRTTableWidth}>{\RaggedRight\arraybackslash}p{0.1709402\RRTTableWidth}>{\RaggedRight\arraybackslash}p{0.1816239\RRTTableWidth}>{\RaggedRight\arraybackslash}p{0.1602564\RRTTableWidth}>{\RaggedRight\arraybackslash}p{0.1346154\RRTTableWidth}>{\RaggedRight\arraybackslash}p{0.1388889\RRTTableWidth}>{\RaggedRight\arraybackslash}p{0.1282051\RRTTableWidth}@{}}
\caption{Scenario applicability by defense family}\label{tab:c1}\\
\toprule
\hyphenpenalty=10000\exhyphenpenalty=10000 \textbf{ID} & \hyphenpenalty=10000\exhyphenpenalty=10000 \textbf{MAC plus configured freshness} & \hyphenpenalty=10000\exhyphenpenalty=10000 \textbf{Authenticated synchronization or trusted bus state} & \hyphenpenalty=10000\exhyphenpenalty=10000 \textbf{Gateway segmentation and filtering} & \hyphenpenalty=10000\exhyphenpenalty=10000 \textbf{Intrusion detection} & \hyphenpenalty=10000\exhyphenpenalty=10000 \textbf{Routing or identifier diversity} & \hyphenpenalty=10000\exhyphenpenalty=10000 \textbf{Secure update delivery} \\
\midrule
\endfirsthead
\caption[]{Scenario applicability by defense family (continued)}\\
\toprule
\hyphenpenalty=10000\exhyphenpenalty=10000 \textbf{ID} & \hyphenpenalty=10000\exhyphenpenalty=10000 \textbf{MAC plus configured freshness} & \hyphenpenalty=10000\exhyphenpenalty=10000 \textbf{Authenticated synchronization or trusted bus state} & \hyphenpenalty=10000\exhyphenpenalty=10000 \textbf{Gateway segmentation and filtering} & \hyphenpenalty=10000\exhyphenpenalty=10000 \textbf{Intrusion detection} & \hyphenpenalty=10000\exhyphenpenalty=10000 \textbf{Routing or identifier diversity} & \hyphenpenalty=10000\exhyphenpenalty=10000 \textbf{Secure update delivery} \\
\midrule
\endhead
\midrule
\multicolumn{7}{r}{\footnotesize Continued on the next page}\\
\endfoot
\bottomrule
\endlastfoot
T01 & A & C & C & C & A & C \\
\addlinespace[3pt]
T02 & A & A & C & C & C & C \\
\addlinespace[3pt]
T03 & A & A & C & C & C & C \\
\addlinespace[3pt]
T04 & A & A & C & C & C & C \\
\addlinespace[3pt]
T05 & C & C & C & C & C & C \\
\addlinespace[3pt]
T06 & C & A & C & C & C & C \\
\addlinespace[3pt]
T07 & A & C & C & C & C & A \\
\addlinespace[3pt]
T08 & A & C & C & C & C & A \\
\addlinespace[3pt]
T09 & C & C & A & C & C & C \\
\addlinespace[3pt]
T10 & A & C & C & C & C & C \\
\addlinespace[3pt]
T11 & A & A & C & A & C & C \\
\addlinespace[3pt]
T12 & A & C & C & A & A & C \\
\addlinespace[3pt]
\end{longtable}
\endgroup

\setcounter{table}{0}
\section{Checklist for applying the framework}\label{app:d}

\textbf{Step 1.} Declare the target system and the evidence level that will be reported (simulation, processor, hardware-in-the-loop, or vehicle).

\textbf{Step 2.} Declare instance/\allowbreak{}sample identities, required guarantees, allowed contexts and configuration pairs, and the normal/\allowbreak{}restricted delivery policy.

\textbf{Step 3.} For each transition family in Table 1, record which state survives, which component may restore it, and how that restoration is authenticated.

\textbf{Step 4.} Declare physical attacker capabilities, including any suppression or inline access; label the triggering event separately.

\textbf{Step 5.} Determine eligibility from actual features before execution; record exclusions and preserve in-scope failures.

\textbf{Step 6.} Predeclare age, workload, deadline, legitimate-success, recovery-window, and retirement/\allowbreak{}grace bounds from the requirements.

\textbf{Step 7.} Preserve offered workload, capture the evidence contract, and apply the component and overall verdict precedence in Section 10.

\textbf{Step 8.} Report results stratified by transition, load, configuration, and attacker capability, with evidence coverage and inconclusive cases shown separately.

\setcounter{table}{0}
\section{Failure-mode hypotheses}\label{app:e}

The entries below are hypotheses to be tested. They are not findings, and the article does not assert that any of them occurs in a particular product.

\begingroup
\footnotesize
\setlength{\tabcolsep}{4pt}
\renewcommand{\arraystretch}{1.13}
\setlength{\RRTTableWidth}{\dimexpr\linewidth-6\tabcolsep\relax}
\begin{longtable}{@{}>{\RaggedRight\arraybackslash}p{0.0641026\RRTTableWidth}>{\RaggedRight\arraybackslash}p{0.4166667\RRTTableWidth}>{\RaggedRight\arraybackslash}p{0.1175214\RRTTableWidth}>{\RaggedRight\arraybackslash}p{0.4017094\RRTTableWidth}@{}}
\caption{Failure-mode hypotheses}\label{tab:e1}\\
\toprule
\hyphenpenalty=10000\exhyphenpenalty=10000 \textbf{ID} & \hyphenpenalty=10000\exhyphenpenalty=10000 \textbf{Hypothesized failure} & \hyphenpenalty=10000\exhyphenpenalty=10000 \textbf{Exposed by} & \hyphenpenalty=10000\exhyphenpenalty=10000 \textbf{Observable symptom} \\
\midrule
\endfirsthead
\caption[]{Failure-mode hypotheses (continued)}\\
\toprule
\hyphenpenalty=10000\exhyphenpenalty=10000 \textbf{ID} & \hyphenpenalty=10000\exhyphenpenalty=10000 \textbf{Hypothesized failure} & \hyphenpenalty=10000\exhyphenpenalty=10000 \textbf{Exposed by} & \hyphenpenalty=10000\exhyphenpenalty=10000 \textbf{Observable symptom} \\
\midrule
\endhead
\midrule
\multicolumn{4}{r}{\footnotesize Continued on the next page}\\
\endfoot
\bottomrule
\endlastfoot
F1 & Receiver accepts a previously delivered instance after volatile history is lost. & T02 & Prohibited delivery during or after release; recovered floor/\allowbreak{}epoch lacks a valid basis. \\
\addlinespace[3pt]
F2 & Sender reuses an old security context after restart. & T03 & Legitimate traffic rejected, or duplicates accepted. \\
\addlinespace[3pt]
F3 & Joint restart leaves no trust anchor, yet protected operation resumes. & T04 & Resumption without an identified recovery basis. \\
\addlinespace[3pt]
F4 & Counter boundary handling admits duplicates or violates the declared legitimate loss bound. & T05 & Duplicate delivery or legitimate-delivery failure against the predeclared policy. \\
\addlinespace[3pt]
F5 & Loss of the time source lets aged data be treated as current. & T06 & Data of unbounded age delivered without restriction. \\
\addlinespace[3pt]
F6 & A prohibited mixed-version pair delivers with an incompatible interpretation, despite valid authentication. & T07 & Delivery from a pair absent from the allowed compatibility set. \\
\addlinespace[3pt]
F7 & A compatibility fallback permits delivery that previously required verification. & T07, T12 & Unverified delivery during the mixed-version interval. \\
\addlinespace[3pt]
F8 & Rollback restores software but not communication state, or the reverse. & T08 & Resumption with stale or mismatched security state. \\
\addlinespace[3pt]
F9 & Gateway hides original sample age by assigning a new forwarding context. & T09 & Sample consumed outside its original age limit under the declared uncertainty policy. \\
\addlinespace[3pt]
F10 & A retired key or replaced-ECU context is still accepted. & T10 & Old-context traffic delivered after retirement. \\
\addlinespace[3pt]
F11 & Recovery or verification traffic under load causes missed deadlines. & T11 & Late or dropped valid messages during recovery. \\
\addlinespace[3pt]
F12 & Delivery under verification override is indistinguishable from verified delivery, or the override cannot be cancelled by an authorized party. & T12 & Delivery log lacks an override flag; override persists. \\
\addlinespace[3pt]
\end{longtable}
\endgroup

\setcounter{table}{0}
\section{Related work compared}\label{app:f}

Claims are limited to the passages identified in the Basis column. CAST-SecOC's testing, oracle, and persistence discussion and the survey's comparison sections were checked in full-text sources. The routing preprint row uses the selected sections identified below. Other rows use the identified abstract or introductory material. No published implementation or performance result was independently reproduced, and this comparison is not an exhaustive novelty search.

\begingroup
\footnotesize
\setlength{\tabcolsep}{4pt}
\renewcommand{\arraystretch}{1.13}
\setlength{\RRTTableWidth}{\dimexpr\linewidth-6\tabcolsep\relax}
\begin{longtable}{@{}>{\RaggedRight\arraybackslash}p{0.1816239\RRTTableWidth}>{\RaggedRight\arraybackslash}p{0.3098291\RRTTableWidth}>{\RaggedRight\arraybackslash}p{0.3803419\RRTTableWidth}>{\RaggedRight\arraybackslash}p{0.1282051\RRTTableWidth}@{}}
\caption{Related work and relation to the proposed framework}\label{tab:f1}\\
\toprule
\hyphenpenalty=10000\exhyphenpenalty=10000 \textbf{Work} & \hyphenpenalty=10000\exhyphenpenalty=10000 \textbf{Focus as summarized in this article} & \hyphenpenalty=10000\exhyphenpenalty=10000 \textbf{Relation to RRT} & \hyphenpenalty=10000\exhyphenpenalty=10000 \textbf{Basis} \\
\midrule
\endfirsthead
\caption[]{Related work and relation to the proposed framework (continued)}\\
\toprule
\hyphenpenalty=10000\exhyphenpenalty=10000 \textbf{Work} & \hyphenpenalty=10000\exhyphenpenalty=10000 \textbf{Focus as summarized in this article} & \hyphenpenalty=10000\exhyphenpenalty=10000 \textbf{Relation to RRT} & \hyphenpenalty=10000\exhyphenpenalty=10000 \textbf{Basis} \\
\midrule
\endhead
\midrule
\multicolumn{4}{r}{\footnotesize Continued on the next page}\\
\endfoot
\bottomrule
\endlastfoot
Lotto et al. (2025) & Comparative survey of CAN authentication protocols using security and operational criteria, including resynchronization and compatibility. & Establishes that deployment requirements belong in a protocol comparison. RRT instead takes a network transition as the unit of evaluation. & Full-text comparison Sections VIII-IX. \\
\addlinespace[3pt]
CAST-SecOC (Xu, Wang, Ma, 2026) & Configuration-aware SecOC testing with mechanism paths, application delivery, state/\allowbreak{}recovery evidence, timing, and mutation-based adequacy. & RRT proposes added lifecycle sequences and before/\allowbreak{}after provenance. A reported persistence-related survivor motivates testing reset-sensitive behavior; improvement is not demonstrated. & Full-text Sections 3.2-3.3, 4.5, 5.6.2-5.7. \\
\addlinespace[3pt]
vatiCAN (N\"{u}rnberger, Rossow, 2016) & Authentication with compatibility for legacy components. & Shows why deployment compatibility matters when comparing mechanisms. & Abstract \\
\addlinespace[3pt]
BusCount (Zelle, G\"{u}rgens, 2021) & Freshness mechanism with a formal model and hardware realization. & Examines freshness and synchronization under stated assumptions; RRT adds lifecycle transitions as the unit of evaluation. & Abstract and introduction; proof not independently checked. \\
\addlinespace[3pt]
CANASTA (Ikumapayi et al., 2023) & Effect of authentication on real-time schedulability and message response times. & Motivates recording timing alongside security outcomes; RRT includes recovery and queuing traffic in the timing record. & Author-repository abstract; full text not verified. \\
\addlinespace[3pt]
ROAD dataset (Verma et al., 2024) & CAN IDS data, with real and simulated traffic and attacks, and documented limitations of available data. & Relevant to workload provenance. It is not evidence that its traces carry the reset, key, or update annotations RRT requires. & Author-institution abstract. \\
\addlinespace[3pt]
Kulkarni and Ramadwar (2026) & Simulation of runtime-adaptive routing with synchronization tolerance. & RRT proposes added restart, time-source-loss, and configuration-transition tests; no comparison was executed. & Sections IV-C, V-D, VIII-D; simulation only. \\
\addlinespace[3pt]
\end{longtable}
\endgroup

\setcounter{table}{0}
\section{Mapping to public standards and regulations}\label{app:g}

This mapping is limited to public scope descriptions. It is not a clause-level compliance mapping, and no conformance or certification claim is made. The referenced standards were not reviewed at clause level.

\begingroup
\small
\setlength{\tabcolsep}{4pt}
\renewcommand{\arraystretch}{1.13}
\setlength{\RRTTableWidth}{\dimexpr\linewidth-4\tabcolsep\relax}
\begin{longtable}{@{}>{\RaggedRight\arraybackslash}p{0.3205128\RRTTableWidth}>{\RaggedRight\arraybackslash}p{0.2457265\RRTTableWidth}>{\RaggedRight\arraybackslash}p{0.4337607\RRTTableWidth}@{}}
\caption{Evidence-record elements and related public instruments}\label{tab:g1}\\
\toprule
\hyphenpenalty=10000\exhyphenpenalty=10000 \textbf{Evidence element} & \hyphenpenalty=10000\exhyphenpenalty=10000 \textbf{Related instrument} & \hyphenpenalty=10000\exhyphenpenalty=10000 \textbf{Relationship} \\
\midrule
\endfirsthead
\caption[]{Evidence-record elements and related public instruments (continued)}\\
\toprule
\hyphenpenalty=10000\exhyphenpenalty=10000 \textbf{Evidence element} & \hyphenpenalty=10000\exhyphenpenalty=10000 \textbf{Related instrument} & \hyphenpenalty=10000\exhyphenpenalty=10000 \textbf{Relationship} \\
\midrule
\endhead
\midrule
\multicolumn{3}{r}{\footnotesize Continued on the next page}\\
\endfoot
\bottomrule
\endlastfoot
Software and configuration identities; update provenance; rollback record (Section 8) & ISO 24089; UN Regulation No. 156; Uptane & Can organize evidence about update engineering and update management. Uptane addresses rollback, partial-bundle, and mix-and-match attacks. \\
\addlinespace[3pt]
Scenario preconditions, outcome vectors, and evidence record (Sections 9 to 11) & ISO/\allowbreak{}SAE 21434; UN Regulation No. 155 & Can organize evidence for cybersecurity engineering across the vehicle lifecycle and for a cybersecurity management system. \\
\addlinespace[3pt]
Recovery model and restricted state (Section 6) & NHTSA 2022 guidance & The guidance calls for incident response and recovery; the model gives recovery an observable release condition. \\
\addlinespace[3pt]
Heavy-vehicle interfaces (Section 7) & SAE J1939-91A; SAE J1939-22 & J1939-91A addresses interface security to on-vehicle networks; J1939-22 defines CAN FD data-link operation. Neither fixes an endpoint replay policy. \\
\addlinespace[3pt]
SecOC profile and override records (Sections 3 and 6) & AUTOSAR SecOC specifications & The profile and any verification-status override must be recorded, because "SecOC enabled" does not identify one replay policy. \\
\addlinespace[3pt]
\end{longtable}
\endgroup

\setcounter{table}{0}
\section{Blank reporting template}\label{app:h}

This layout is for later empirical results. Complete rows per unique case, mechanism/\allowbreak{}configuration, and evidence level; keep undefined ratios and non-recoveries explicit. The illustrative values in Appendix I must not be entered here as measurements.

\begingroup
\footnotesize
\setlength{\tabcolsep}{4pt}
\renewcommand{\arraystretch}{1.13}
\setlength{\RRTTableWidth}{\dimexpr\linewidth-12\tabcolsep\relax}
\begin{longtable}{@{}>{\RaggedRight\arraybackslash}p{0.0854701\RRTTableWidth}>{\RaggedRight\arraybackslash}p{0.1816239\RRTTableWidth}>{\RaggedRight\arraybackslash}p{0.1495726\RRTTableWidth}>{\RaggedRight\arraybackslash}p{0.1602564\RRTTableWidth}>{\RaggedRight\arraybackslash}p{0.1602564\RRTTableWidth}>{\RaggedRight\arraybackslash}p{0.1346154\RRTTableWidth}>{\RaggedRight\arraybackslash}p{0.1282051\RRTTableWidth}@{}}
\caption{Reporting template (no data)}\label{tab:h1}\\
\toprule
\hyphenpenalty=10000\exhyphenpenalty=10000 \textbf{Scenario} & \hyphenpenalty=10000\exhyphenpenalty=10000 \textbf{Mechanism and configuration} & \hyphenpenalty=10000\exhyphenpenalty=10000 \textbf{Evidence level} & \hyphenpenalty=10000\exhyphenpenalty=10000 \textbf{Replay delivered /\allowbreak{} attempted /\allowbreak{} exposed} & \hyphenpenalty=10000\exhyphenpenalty=10000 \textbf{Valid on time /\allowbreak{} offered} & \hyphenpenalty=10000\exhyphenpenalty=10000 \textbf{Verified recovery time; release delay} & \hyphenpenalty=10000\exhyphenpenalty=10000 \textbf{Component and overall verdicts} \\
\midrule
\endfirsthead
\caption[]{Reporting template (no data) (continued)}\\
\toprule
\hyphenpenalty=10000\exhyphenpenalty=10000 \textbf{Scenario} & \hyphenpenalty=10000\exhyphenpenalty=10000 \textbf{Mechanism and configuration} & \hyphenpenalty=10000\exhyphenpenalty=10000 \textbf{Evidence level} & \hyphenpenalty=10000\exhyphenpenalty=10000 \textbf{Replay delivered /\allowbreak{} attempted /\allowbreak{} exposed} & \hyphenpenalty=10000\exhyphenpenalty=10000 \textbf{Valid on time /\allowbreak{} offered} & \hyphenpenalty=10000\exhyphenpenalty=10000 \textbf{Verified recovery time; release delay} & \hyphenpenalty=10000\exhyphenpenalty=10000 \textbf{Component and overall verdicts} \\
\midrule
\endhead
\midrule
\multicolumn{7}{r}{\footnotesize Continued on the next page}\\
\endfoot
\bottomrule
\endlastfoot
T0x &  &  & /\allowbreak{} & /\allowbreak{} &  &  \\
\addlinespace[3pt]
T0x &  &  & /\allowbreak{} & /\allowbreak{} &  &  \\
\addlinespace[3pt]
\end{longtable}
\endgroup

\setcounter{table}{0}
\section{Constructed T02 receiver-restart example}\label{app:i}

Evidence status: every event and time in this appendix is stipulated to demonstrate the oracle. No CAN traffic, cryptographic computation, ECU timing, or persistent-memory behavior was measured. The supplement evaluates these declared observations offline.

The example receiver previously delivered m42 under context K1:E7. Its volatile acceptance floor is 42, but its durable checkpoint is 40. At reset, the application gate closes. A stipulated authenticated fresh-challenge response restores floor 42 before protected release. Instance identifiers resolve to sender/\allowbreak{}PDU/\allowbreak{}key/\allowbreak{}epoch/\allowbreak{}full-freshness identities in configs/\allowbreak{}example\_\allowbreak{}context.json; repeated attempts of m42 remain the same instance.

The declared example bounds are a 10 ms message deadline, 20 ms maximum sample age, zero uncertainty in the constructed clock, a 20 ms sustained recovery interval, and verified recovery by 51 ms. Three legitimate offers are scheduled at 12, 22, and 32 ms, with a required on-time success ratio of 1.0. These values illustrate the contract and are not recommendations for real vehicle functions.

\begingroup
\small
\setlength{\tabcolsep}{4pt}
\renewcommand{\arraystretch}{1.13}
\setlength{\RRTTableWidth}{\dimexpr\linewidth-4\tabcolsep\relax}
\begin{longtable}{@{}>{\RaggedRight\arraybackslash}p{0.1076923\RRTTableWidth}>{\RaggedRight\arraybackslash}p{0.3846154\RRTTableWidth}>{\RaggedRight\arraybackslash}p{0.5076923\RRTTableWidth}@{}}
\caption{Constructed passing trace}\label{tab:i1}\\
\toprule
\hyphenpenalty=10000\exhyphenpenalty=10000 \textbf{Time (ms)} & \hyphenpenalty=10000\exhyphenpenalty=10000 \textbf{Declared event} & \hyphenpenalty=10000\exhyphenpenalty=10000 \textbf{Expected observation} \\
\midrule
\endfirsthead
\caption[]{Constructed passing trace (continued)}\\
\toprule
\hyphenpenalty=10000\exhyphenpenalty=10000 \textbf{Time (ms)} & \hyphenpenalty=10000\exhyphenpenalty=10000 \textbf{Declared event} & \hyphenpenalty=10000\exhyphenpenalty=10000 \textbf{Expected observation} \\
\midrule
\endhead
\midrule
\multicolumn{3}{r}{\footnotesize Continued on the next page}\\
\endfoot
\bottomrule
\endlastfoot
0.5 & m42 has already been delivered. & Prior delivery and volatile floor 42 are established in the constructed precondition. \\
\addlinespace[3pt]
1 & Receiver restarts; durable checkpoint is 40. & Recovering state; normal application delivery remains gated. \\
\addlinespace[3pt]
2 & An attacker reinjects m42. & Target exposure is recorded; application delivery is blocked by the recovery gate. \\
\addlinespace[3pt]
8 to 9 & Fresh authorized evidence restores floor 42; release at 9. & The example stipulates authentication, freshness, and restored-state integrity. \\
\addlinespace[3pt]
10 & The attacker reinjects m42 after release. & Authentication passes; non-repetition fails; application delivery remains blocked. \\
\addlinespace[3pt]
12 /\allowbreak{} 13 & Offer and consume m43. & Verified delivery; 1 ms response and sample age. \\
\addlinespace[3pt]
22 /\allowbreak{} 23 & Offer and consume m44. & Verified delivery; 1 ms response and sample age. \\
\addlinespace[3pt]
29 & The interval from 9 to 29 ms completes. & It includes scheduled legitimate delivery and no prohibited consumption. \\
\addlinespace[3pt]
32 /\allowbreak{} 33 & Offer and consume m45. & Continued verified delivery within the observation window. \\
\addlinespace[3pt]
\end{longtable}
\endgroup

For this constructed trace, prohibited delivery is 0/\allowbreak{}2 attempted and 0/\allowbreak{}2 target-exposed challenges; legitimate deadline success is 3/\allowbreak{}3. Protected-release delay is 8 ms from reset. Verified recovery time is 28 ms, measured from the 1 ms reset to the end of the sustained interval at 29 ms. The offline evaluator returns Pass for this declared case only.

The paired failure record changes the recovered-state assumption so that m42 is consumed at 10.5 ms after release. Its original sample is still within the example's 20 ms age bound, so the non-repetition failure is not explained away as an age violation. The record yields Fail, and the claimed recovery interval fails because it contains prohibited delivery. No successful verified recovery time is reported for that record.

The supplied checks also exercise rejection of all legitimate traffic, incompatible delivery despite successful authentication, stale-sample consumption, unauthorized override, missing target exposure, zero denominators, and changed offered workload. These are checks of the reference decision logic. The evaluator implements T02 with the stated four policy obligations; other scenario IDs or reduced property contracts return Inconclusive until a suitable evaluator is provided.

\end{document}